\documentclass[sigconf,screen,nonacm]{acmart}
\AtBeginDocument{%
  }

\copyrightyear{2027}
\acmYear{2027}
\setcopyright{cc}
\setcctype{by}
\acmConference[ASPDAC '27]{32nd Asia and South Pacific Design Automation Conference}{January 25--28, 2027}{Tokyo, Japan}
\acmBooktitle{32nd Asia and South Pacific Design Automation Conference (ASPDAC '27), January 25--28, 2027, Tokyo, Japan}

\begin{document}

\title[An Area-Efficient CIM-Based Ising Annealer for Large-Scale Traveling Salesman Problem]{An Area-Efficient CIM-Based Ising Annealer with Folded Mapping and Cooling-Scheduled Parallel Swaps Strategy for Large-Scale Traveling Salesman Problem}
\titlenote{This paper has been accepted for publication at the 32nd Asia and South Pacific Design Automation Conference (ASP-DAC 2027), Tokyo, Japan, January 25--28, 2027.}

\author{Ruihao He}
\affiliation{%
  \department{Microelectronics Thrust}
  \institution{The Hong Kong University of Science and Technology (Guangzhou)}
  \city{Guangzhou}
  \country{China}
}
\affiliation{%
  \institution{Guangdong-Macao Joint Laboratory for Modular Chip Design and Testing}
  \city{Guangzhou}
  \country{China}
}
\email{rhe666@connect.hkust-gz.edu.cn}

\author{Cong Wang}
\affiliation{%
  \department{Microelectronics Thrust}
  \institution{The Hong Kong University of Science and Technology (Guangzhou)}
  \city{Guangzhou}
  \country{China}
}
\email{cwang841@connect.hkust-gz.edu.cn}

\author{Liangcheng Zhao}
\affiliation{%
  \department{Microelectronics Thrust}
  \institution{The Hong Kong University of Science and Technology (Guangzhou)}
  \city{Guangzhou}
  \country{China}
}
\email{lzhao735@connect.hkust-gz.edu.cn}

\author{Shaoxuan Li}
\affiliation{%
  \department{Microelectronics Thrust}
  \institution{The Hong Kong University of Science and Technology (Guangzhou)}
  \city{Guangzhou}
  \country{China}
}
\email{slieu@connect.hkust-gz.edu.cn}

\author{Hongwu Jiang}
\authornote{Corresponding author.}
\affiliation{%
  \department{Microelectronics Thrust}
  \institution{The Hong Kong University of Science and Technology (Guangzhou)}
  \city{Guangzhou}
  \country{China}
}
\email{hongwujiang@hkust-gz.edu.cn}
\renewcommand{\shortauthors}{Ruihao He et al.}
\begin{abstract}
Ising model-based annealers have emerged as promising hardware platforms for solving NP-hard combinatorial optimization problems (COPs), and compute-in-memory (CIM) based Ising annealers further offer notable advantages in reducing data movement. However, for large-scale Traveling Salesman Problems (TSPs), conventional analog CIM-based annealers suffer from inefficient mapping, as sparse weights around the array diagonal require oversized arrays, causing low utilization, severe IR drop, and degraded accuracy; meanwhile, sequential simulated annealing (SA) limits convergence speed. To address these challenges, this work presents an area-efficient CIM-based Ising annealer with two key innovations. First, a folded mapping scheme compacts sparse weights into a significantly smaller CIM array, improving utilization and mitigating IR-drop-induced accuracy degradation. Second, a Cooling-scheduled Parallel Swaps Strategy enables parallel spin swaps, accelerating annealing without compromising convergence quality. Evaluated on 29- to 150-city TSPs under a fully connected Ising model, the proposed design achieves up to 99.9\% of the theoretical optimum while reducing normalized area by up to 68\% and time-to-solution by 25\% compared with state-of-the-art designs.
\end{abstract}



\maketitle

\section{Introduction}

Combinatorial optimization problems (COPs) are ubiquitous in modern science and engineering, ranging from logistics, route planning, VLSI design, drug discovery and telescope observation scheduling \cite{Matai2010TSP}. Among these, the Traveling Salesman Problem (TSP) is a representative NP-hard challenge, embodying the fundamental complexity of finding an optimal path within a factorially expanding search space \cite{reinelt1991tsplib}. As the input scale increases, solving TSP on conventional von Neumann architectures becomes prohibitive. 
%As the input scale increases, the computational demand for TSP on conventional von Neumann architectures becomes prohibitive due to the exponential growth of potential solutions.  
To address this, Ising annealers have emerged as a promising hardware paradigm, mapping the TSP's constraints and objective functions onto a spin-based Hamiltonian to search near-optimal solutions \cite{Lucas_Ising_NP}. %through energy minimization.

\begin{figure}[!t] \centering \includegraphics[width=\columnwidth]{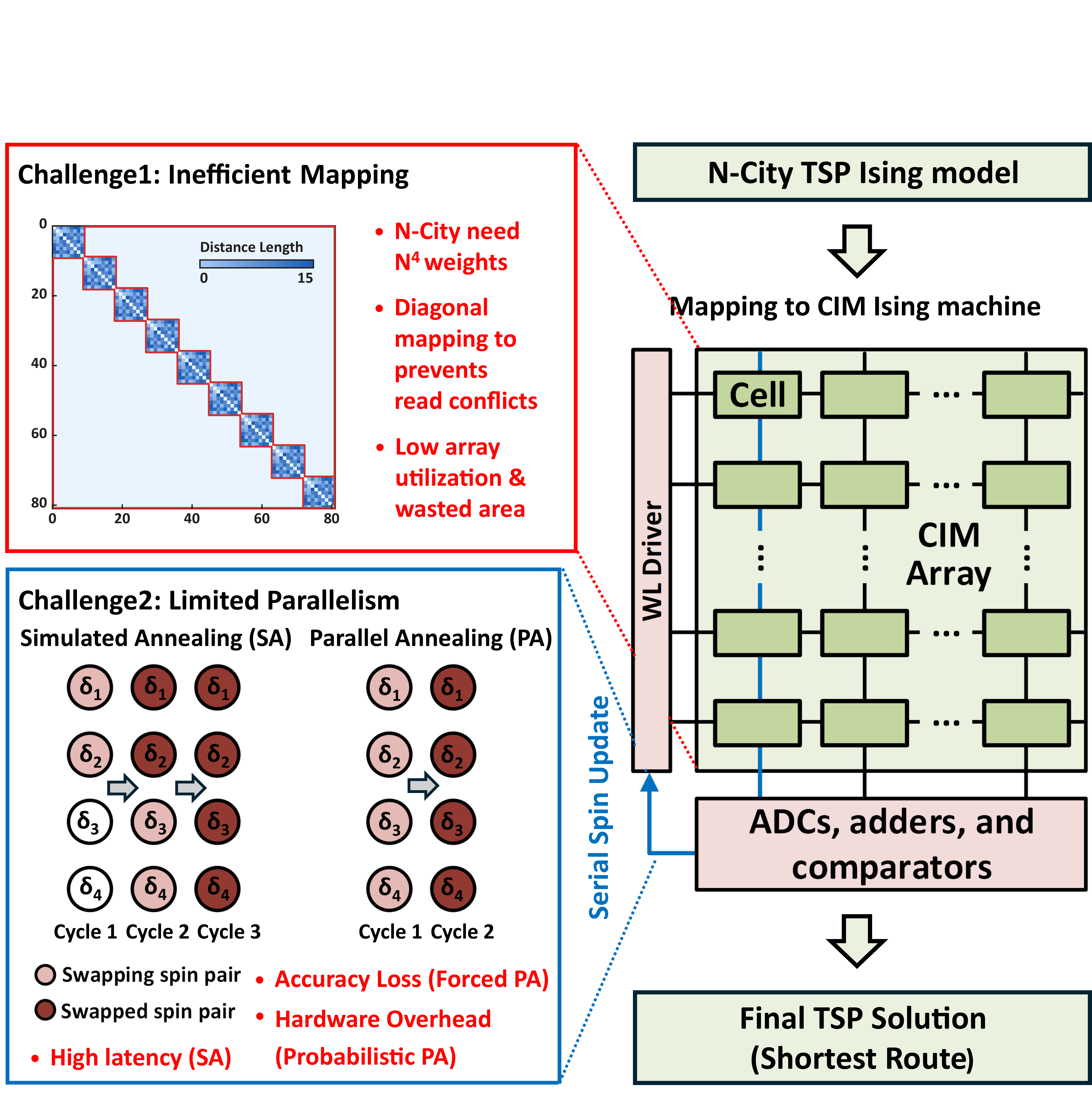} \caption{Challenges in CIM-based Ising annealer for TSP and solutions proposed in this work.} \label{fig1} \end{figure}

To implement large-scale Ising annealers, Compute-in-Memory (CIM) architectures have demonstrated remarkable efficiency \cite{Chiang_ReAIM, yamamoto2020statica, Lu_Clustered_Annealer, Kong_Compute_in_Memory, Chu_Annealing_Processor, Su_CIM_Spin, xie2022ising, liu2025enhancing}. For TSP, the energy evaluation requires intensive multiply-and-accumulate (MAC) operations between a spin vector and a weight matrix. Analog or mixed-signal CIM designs perform these calculations directly in memory, greatly reducing data movement between the processing unit and memory. This advantage is further enhanced by emerging non-volatile memory (eNVM)-based CIM design through higher storage density and lower read power~\cite{Hsu_Nonvolatile, He_InfoX}. This locality makes CIM inherently efficient for storing and processing the pairwise distance matrix in TSP.
%CIM designs, especially those based on analog or mixed-signal arrays, perform these calculations directly within the memory, effectively eliminating the massive data movement between the processing unit and memory. The localized computing nature of CIM is particularly suitable for storing and processing the pairwise distance among a large number of cities in TSP.

Nevertheless, mapping large-scale TSP onto practical CIM hardware reveals two major challenges as shown in Figure 1. First, the inherent sparsity and symmetry of the TSP weight matrix lead to severe mapping inefficiency. Conventional column-wise mapping places active weights sparsely, often near the diagonal \cite{Lu_Clustered_Annealer}, leaving much of the CIM array underutilized. %Conventional column-wise mapping schemes result in a sparse distribution of active weights (often clustered near the diagonal) \cite{Lu_Clustered_Annealer} , leaving a large portion of the CIM array underutilized. 
For large-scale TSP instances, this redundancy necessitates large memory arrays, which not only incur substantial area overhead but also aggravate IR-drop along the bitlines (BLs), introducing computational noise that degrades solution accuracy.
Second, the high-dimensional energy landscape of TSP poses a convergence challenge. Traditional simulated annealing (SA) algorithms typically flip one spin at a time, resulting in a serial bottleneck that leads to an unacceptable "Time-to-solution" (TTS) as the number of cities scales. Although prior studies have explored parallel-update strategies \cite{
yamamoto2020statica, liu2025enhancing}, these methods often either introduce noticeable solution degradation or rely on additional processing circuits, offsetting the efficiency advantage of CIM-based implementations.

To address these issues, this work presents a 2T1R CIM-based Ising annealer for large-scale TSP solving. We introduce a Folded Mapping scheme that exploits TSP weight redundancy and compacts weights into a much smaller CIM footprint. %We introduce a Folded Mapping scheme that exploits the structured redundancy of TSP weights, compacting them into a dense organization within a much smaller CIM footprint. 
This approach maximizes hardware utilization and effectively mitigates IR-drop errors. Furthermore, we develop a Cooling-Scheduled Parallel Swaps (CSPS) strategy. By dynamically enabling parallel spin updates under a convergence-aware schedule, our design breaks the sequential update constraint, significantly accelerating convergence without sacrificing solution quality.

%The rest of this paper is organized as follows. Section 2 introduces the background on the Ising formulation for TSP and CIM-based Ising annealers. Section 3 presents the proposed folded mapping, 2T1R CIM architecture, and cooling-scheduled parallel swaps strategy. Section 4 provides simulation results and corresponding analysis. Finally, Section 5 concludes this paper.

\section{Background}

\subsection{Ising model and Simulated Annealing}

\begin{figure}[!t] 
\centering \includegraphics[width=0.8\columnwidth]{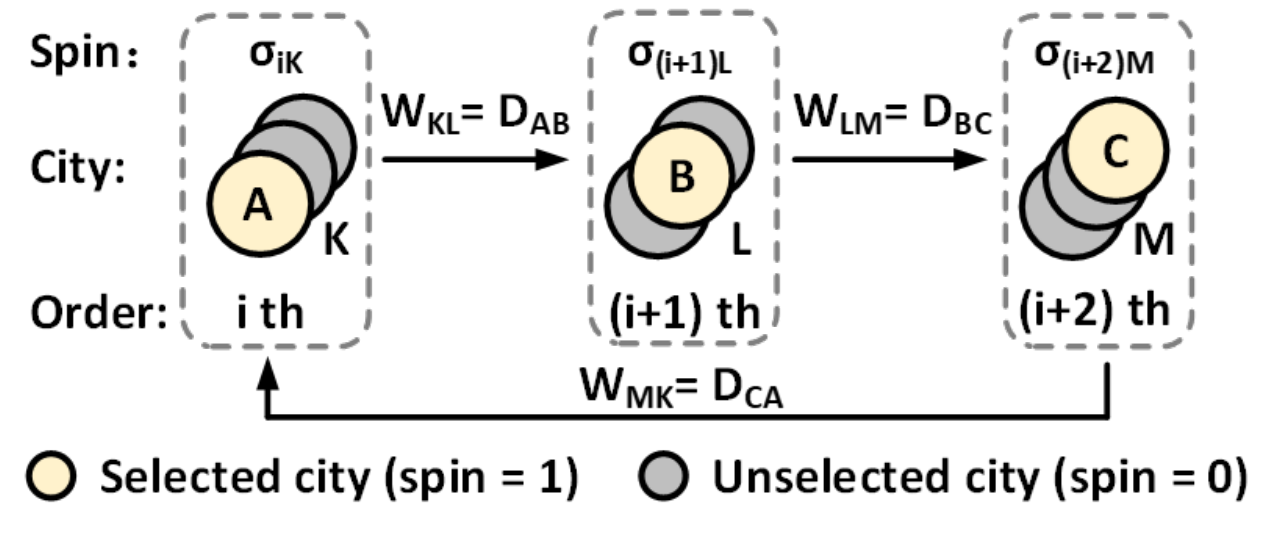} 
\captionsetup{justification=raggedright,singlelinecheck=false}
\caption{Ising model for TSP.} \label{fig:ising_background} 
\end{figure}

For a TSP with $N$ cities, the Ising formulation uses $N^2$ binary spins, where $\sigma_{ik}$ indicates whether city $k$ is assigned to visiting order $i$. In the permutational Boltzmann machine (PBM) formulation \cite{Bagherbeik_Permutational_Boltzmann}, the route is directly represented as a valid permutation and updated by swapping two visiting orders, avoiding infeasible states during annealing. The corresponding TSP Hamiltonian is simplified as
\begin{equation}
H_{\mathrm{TSP}} =
\sum_i \sum_{k \neq l} W_{kl}\sigma_{ik}\sigma_{(i+1)l}
\label{eq:tsp_pbm}
\end{equation}

Figure 2 shows that each term $W_{kl}\sigma_{ik}\sigma_{(i+1)l}$ represents one route transition from visiting order $i$ to $(i+1)$, and the Hamiltonian in equation (\ref{eq:tsp_pbm}) directly corresponds to the accumulated route distance.

Simulated Annealing (SA) is a widely used stochastic algorithm to find the ground state of the Ising Hamiltonian \cite{Yamaoka_20k_Ising, Yoshimura_CMOS_Annealing}. The algorithm explores the energy landscape by performing spin flips based on the Metropolis criterion: a flip is accepted with a probability $P = \exp(-\Delta H / T)$, where $\Delta H$ is the energy change and $T$ is the temperature. In conventional hardware implementations, SA is executed sequentially—flipping one spin at a time to ensure the system reaches thermal equilibrium correctly. However, as weight scales quadratically with the number of cities, this serial approach leads to a massive increase in TTS. 
 For TSP solving, the dependency of SA is more explicit under swap-based updates, since exchanging one city pair also changes the route costs associated with neighboring visiting positions. Several methods have been explored to improve parallelism \cite{yamamoto2020statica, Lu_Clustered_Annealer,liu2025enhancing}. Although parallelizing flips can accelerate the process, it introduces the risk of "parallel update noise," where simultaneous flips of correlated spins lead to energy instability.  Stochastic cellular automata annealing (SCA) \cite{yamamoto2020statica} enables conditional parallel updates based on update probabilities, but it requires additional processing units and introduces extra hardware and control overhead.

\subsection{CIM-Based Ising Annealer for TSP}

Compute-in-Memory (CIM) architectures, particularly those using analog crossbar arrays, provide a natural fit for the $O(N^2)$ energy evaluation in the Ising model. By encoding spins as voltages and weights as conductance (or stored charge), the energy contribution $\sum J_{ij} \sigma_j$ can be computed via Kirchhoff’s Current Law (KCL) on the BLs. These analog partial sums are then converted into digital values by analog-to-digital converters (ADCs) for subsequent state evaluation and route update.
Despite its efficiency, analog CIM faces a "Scalability-Precision" trade-off. Under this computation paradigm, the pairwise distance coefficients $W_{kl}$ of an $N$-city TSP are organized as an $N \times N$ distance matrix. In this paper, such an $N \times N$ matrix is referred to as a block. Due to the operating mechanism of conventional analog CIM, where one activated WL drives the entire row and one BL is attached to all cells along the same column, readout conflicts arise if multiple partial terms share the same column resources. To avoid such conflicts, $N$ independent blocks are required, leading to an array organization in which the distance blocks can only be placed along the diagonal. As the TSP size grows, the bitline length increases to accommodate more spins, leading to significant IR-drop. This parasitic voltage drop distorts the analog summation, causing the hardware to miscalculate the energy change $\Delta H$. Consequently, a compact, high-utilization mapping is essential for reducing area overhead and mitigating accuracy degradation in large-scale TSP solvers. %Consequently, achieving a compact and high-utilization mapping is not just an area-saving goal, but a prerequisite for maintaining computational accuracy in large-scale TSP solvers. 
Previous clustering-based methods reduce array size \cite{Chu_Annealing_Processor, Kong_Compute_in_Memory, Lu_Clustered_Annealer}, but they do not fundamentally change the mapping pattern, leaving array utilization low. %Previous studies have attempted to reduce the array size through clustering-based methods \cite{Chu_Annealing_Processor}\cite{Kong_Compute_in_Memory}\cite{Lu_Clustered_Annealer}, but such approaches do not fundamentally change the mapping pattern, and the resulting utilization of the array remains low.

\begin{figure}[!t]
\centering
\includegraphics[width=\columnwidth]{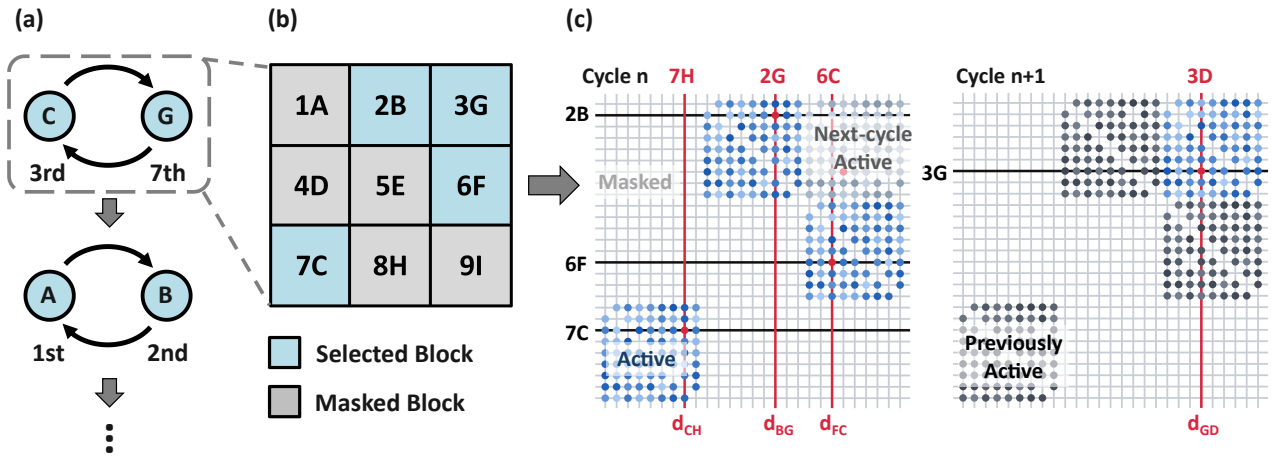}
\captionsetup{justification=raggedright,singlelinecheck=false}
\caption{City-order swap evaluation under folded mapping for a 9-city TSP: (a) candidate-swap sequence, (b) target-block selection, and (c) swap operation in the CIM array.}
\label{fig3}
\end{figure}

\section{Proposed Design}

\subsection{Folded Mapping}

For an $N$-city TSP, the Ising Hamiltonian requires a total of $N^2$ spins, and the corresponding coupling matrix $J$, of size $N^2 \times N^2$, is characterized by significant structured sparsity and symmetry. Specifically, in conventional column-wise mapping, many blocks in the $J$ matrix remain zero due to the constraints (e.g., a city cannot be in two positions simultaneously), leading to extremely low array utilization. The valid pairwise distances are represented by a distance matrix block $\mathbf{D}=[d_{u,v}] \in \mathbb{R}^{N \times N}$, where $d_{u,v}$ denotes the distance from city $u$ to city $v$ (with diagonal entries ignored since self-transitions are invalid).
In our CIM-based evaluation, each visiting order $k \in \{0, \dots, N-1\}$ is associated with one logical distance block, which evaluates the route segment from the city at order $k$ to the city at order $(k+1)\bmod N$. Consequently, each logical block stores a complete $N \times N$ distance matrix, and its output corresponds to a single route-distance term. 

 To optimize hardware efficiency, we propose a Folded Mapping scheme that packs these $N$ logical blocks into a compact $F \times F$ physical block grid, where $F=\lceil \sqrt{N} \rceil$. Unlike conventional diagonal mapping that leaves the majority of the array underutilized, the proposed scheme arranges blocks in a row-major order (from left to right and top to bottom) until all $N$ order-associated blocks are placed. Remaining positions in the grid are permanently masked. This logical-to-physical transformation reduces the required physical array footprint from $N^2 \times N^2$ to $(FN)\times(FN)$. Such a condensed organization significantly enhances array utilization and reduces array scale, effectively mitigating accuracy degradation caused by IR-drop in large-scale analog MAC operations.

The total cost of a candidate route $\mathbf{r}=(r_0,r_1,\ldots,r_{N-1})$ is given by
\begin{equation}
C(\mathbf{r})=\sum_{k=0}^{N-1} d_{r_k,r_{(k+1)\bmod N}}
\label{eq:tsp_cost}
\end{equation}
The proposed folded mapping preserves the original TSP Hamiltonian, only altering its physical placement and execution schedule within the CIM array to improve density.

The city-order swap process under folded mapping is illustrated in Figure 3. As shown in Figure 3(a) for a 9-city example, the cities are first randomly grouped
into candidate city pairs before each iteration, and then these pairs are randomly permuted to define the swap-evaluation sequence in the current iteration. The machine subsequently
examines candidate swaps sequentially according to this randomized order. For
any given swap, only the route transitions adjacent to the two exchanged city
orders are affected. Therefore, only the corresponding partial distances need to
be re-evaluated, bypassing the need for a full route-cost recomputation.

Figure 3(b) depicts the mapping of these affected transitions to physical blocks. Once a candidate city pair is selected, the controller first identifies the visiting orders influenced by the swap, and then locates the physical blocks that store the corresponding distance terms. Since the proposed mapping associates each logical block with one visiting order, different route transitions can be compactly interleaved within the downsized physical array.

The actual swap execution under the proposed folded mapping is detailed in Figure 3(c). Considering a route $A$-$B$-$C$-$D$-$E$-$F$-$G$-$H$-$I$, cities $C$ and $G$ are selected for swapping. In this case, only the route transitions adjacent to the two exchanged visiting orders are affected. Therefore, four distance blocks, i.e., Block 2, 3, 6, and 7, need to be activated to evaluate the changed partial route costs, where each block stores the pairwise distances between the cities at the current order and those at the next order. However, these target blocks may encounter resource contention; for instance, Block 3 shares the same physical block row and block column as Block 2 and Block 6, respectively, preventing simultaneous access. To resolve this, the evaluation is partitioned into two cycles. In the first cycle, Block 2, Block 6, and Block 7 are activated simultaneously, while Block 3 remains masked. In the second cycle, Block 3 is activated and read out independently. The analog outputs from the activated blocks are digitized by the ADCs and accumulated across the two cycles to obtain the changed route-cost ($d_{CH}+d_{BG}+d_{FC}+d_{GD}$), which is then compared with the currently stored best candidate cost for swap decision. This example illustrates how the proposed folded mapping supports correct swap-based TSP evaluation under compact block placement and cycle-wise conflict resolution.

%\begin{figure*}[!t] \centering \includegraphics[width=0.9\textwidth]{Fig4.pdf} 
%\caption{Proposed 2T1R CIM architecture: (a) array organization, (b) activated-cell read operation, and (c) masked-cell operation. A cell contributes to the computation only when both the WL and mask-off signals are asserted.}\label{fig4} 
%\end{figure*}

\begin{figure}[!t] \centering \includegraphics[width=\columnwidth]{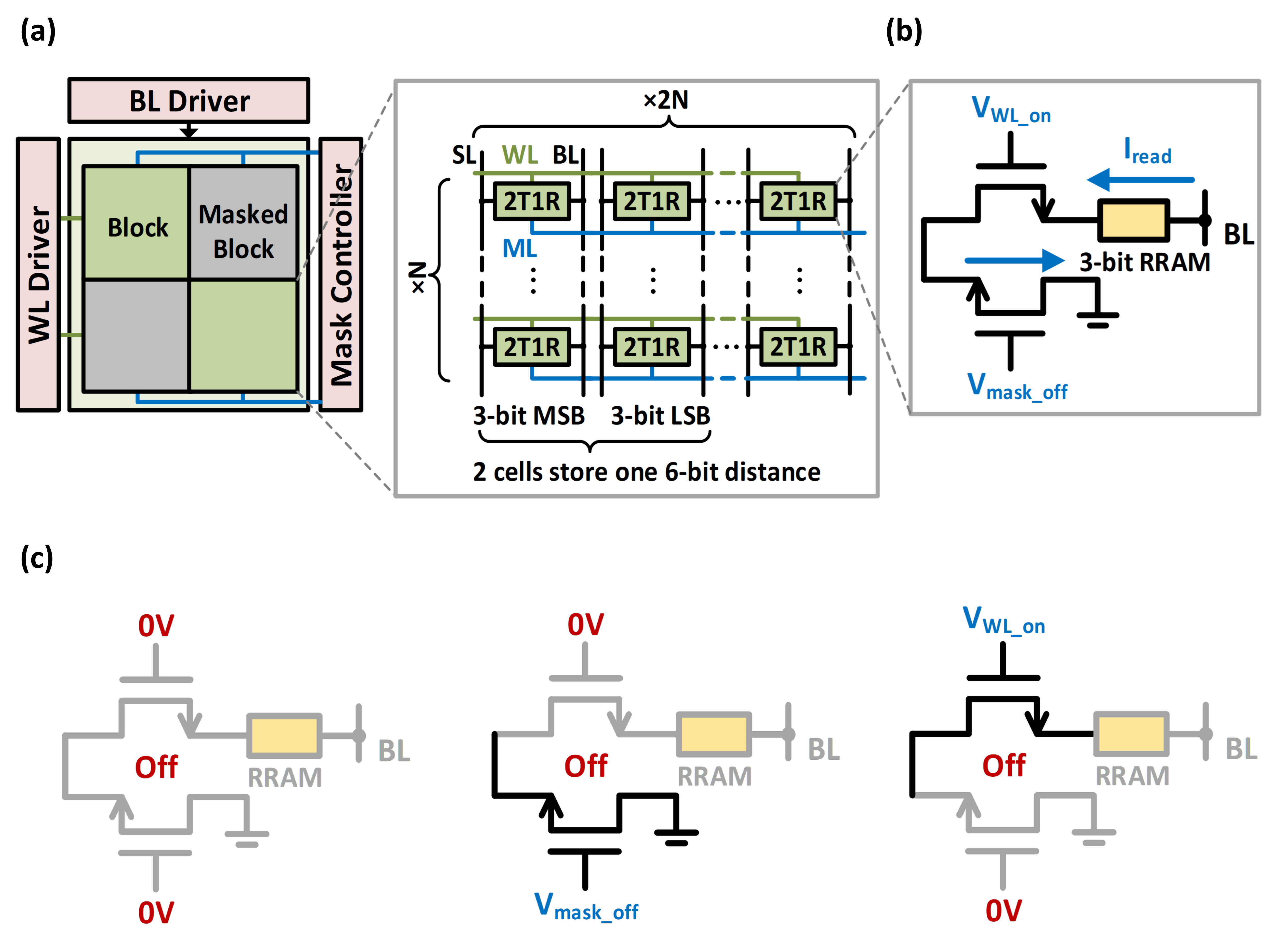} 
\caption{Proposed 2T1R CIM architecture: (a) array organization, (b) activated-cell read operation, and (c) masked-cell operation. A cell contributes to the computation only when both the WL and mask-off signals are asserted.}\label{fig4} 
\end{figure}

\subsection{2T1R CIM cell and Block-Level Masking}

%The conventional 1T1R cell structure falls short of supporting the proposed folded mapping scheme, which necessitates block-wise activation and deactivation to isolate distinct logical transition blocks residing within the same physical array. To address this, our design adopts a two-transistor-one-RRAM (2T1R) CIM cell architecture.
The conventional 1T1R cell structure falls short of supporting the proposed folded mapping, which requires block-wise activation and isolation of distinct logical transition blocks collocated within the same physical array. Prior two-transistor-one-RRAM (2T1R) PIM designs have demonstrated that an additional access transistor provides greater flexibility in dataflow and array-level control~\cite{Kim_INCA}. Leveraging this additional control degree of freedom, we employ a 2T1R CIM cell architecture to realize the block-level masking required by folded mapping.
As depicted in Figure 4, each distance coefficient is quantized to 6-bit precision and mapped across two adjacent 2T1R cells, one storing the 3-bit most significant bits (MSBs) and the other storing the 3-bit least significant bits (LSBs). Consequently, to accommodate an $N$-city TSP logical block, the CIM array footprint is structured with $N$ rows and $2N$ columns. Within each 2T1R cell, the RRAM device stores the 3-bit partial weight as its conductance state, while the two access transistors are governed by independent control signals. Specifically, the top transistor is driven by the row-selection signal ($V_{\mathrm{WL\_on}}$) through Wordlines (WL), and the bottom one is controlled by the block-mask signal ($V_{\mathrm{mask\_off}}$) through Masklines (ML). A cell actively contributes to the read operation only when both signals are asserted simultaneously. Otherwise, the dual-transistor gating ensures the cell remains completely disconnected (masked) from the active read path.

Operationally, this masking mechanism is enforced at the granularity of a single distance block. During a given annealing cycle, only the target blocks, which typically located along a selected wrapped diagonal, are activated by the joint assertion of city-state inputs and block-mask signals. All other blocks are effectively decoupled from the BLs via the ML access transistor. For the activated blocks, the programmed conductances of the MSB and LSB cells are read out concurrently under the applied $V_{\mathrm{WL\_on}}$. The resulting BL currents, which represent the partial route-distance terms, are then digitized and appropriately weighted to reconstruct the full 6-bit distance contribution. By leveraging this topology, active blocks can be evaluated simultaneously without cross-interference, while inactive blocks are prevented from introducing parasitic loading or sneak-path currents. Ultimately, compared to conventional 1T1R implementations, the proposed 2T1R structure provides the requisite fine-grained isolation for folded mapping, ensuring high-fidelity, conflict-free parallel readouts under the 6-bit storage scheme.

\subsection{Overall Architecture}

\begin{figure}[!t] \centering \includegraphics[width=0.8\columnwidth]{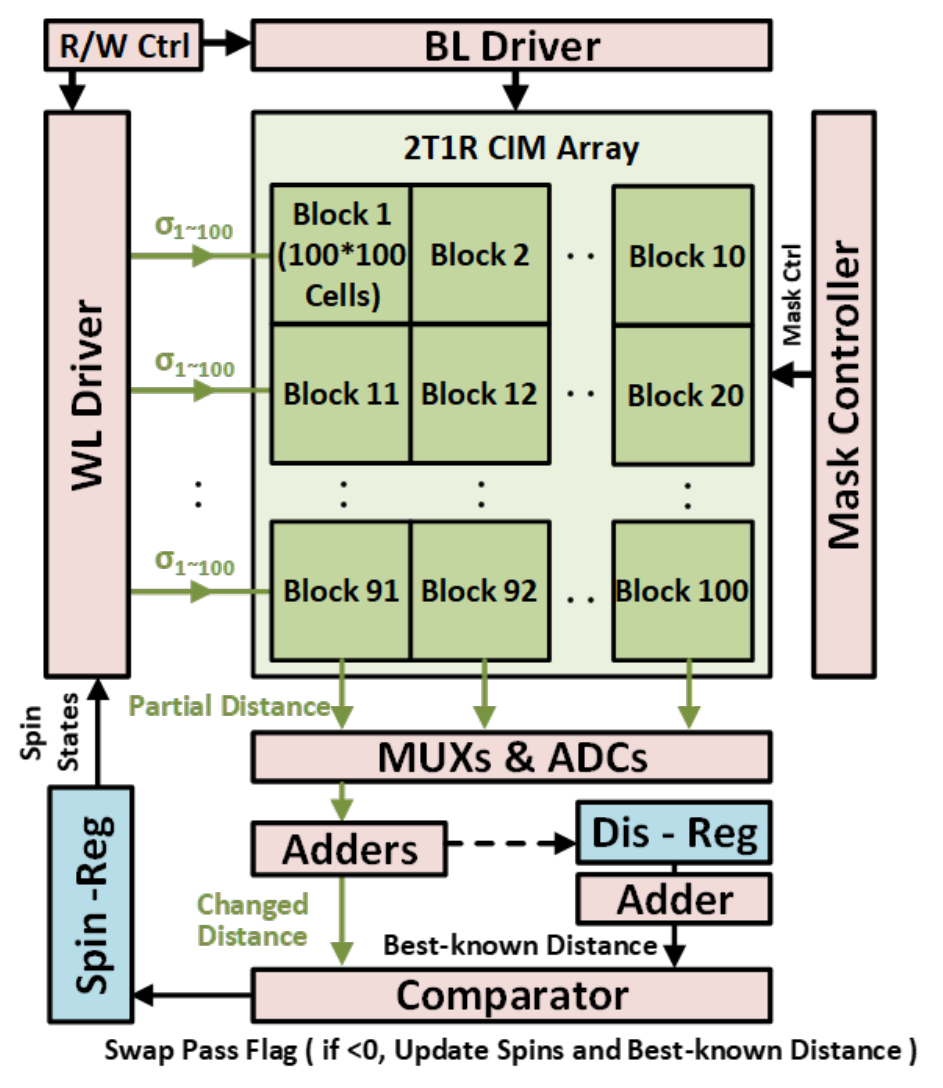} \caption{Overall architecture of the 2T1R CIM-based
Ising annealer.} \label{fig2} \end{figure}

Figure 5 shows the overall architecture of the proposed 2T1R CIM-based Ising annealer tailored for TSP solving. Using the KroA100 benchmark as a representative case, the design employs a folded-mapping-based 2T1R RRAM CIM array as the computation core, together with peripheral circuits for swap control, dual-ADC distance readout, digital shift-add reconstruction, route-cost accumulation, and annealing update.
Under this weight-stationary organization, the distance coefficients are stored in the CIM array, while the city-order states are applied through the peripheral drivers. This approach avoids frequent weight reprogramming, making it particularly suitable for eNVM technologies like RRAM, since read operations are significantly more energy-efficient than write operations.

Taking the KroA100 benchmark shown in Fig.~5 as an example, the folded mapping organizes the CIM core into a $10 \times 10$ physical block grid, where each block contains $100 \times 100 \times 2$ cells and stores one 6-bit distance matrix. During swap evaluation, the controller first identifies the route transitions affected by the selected city pair and maps them to the corresponding physical blocks. Since multiple target blocks may share the same physical block row or column, they are scheduled into one or multiple read cycles according to the block-conflict condition. In each cycle, only the required conflict-free blocks are activated, so that the proposed folded mapping enables compact block placement together with structured multi-block execution.

During operation, the active blocks generate analog bitline outputs corresponding to the required partial route-distance terms. For each active block, the MSB and LSB outputs are digitized by two 3-bit ADC paths and then combined through digital shift-add logic to reconstruct the 6-bit distance values. These reconstructed distances are buffered in the distance register (Dis-Reg) and accumulated by digital adders to obtain the changed route-cost associated with the candidate swap. The updated route-cost is then compared with the currently stored best-known route-cost to generate the swap-pass decision. If the swap is accepted, the city-order states are updated accordingly; otherwise, the current route is retained and the machine proceeds to the next candidate swap. In this way, the proposed design forms a complete mixed-signal annealing loop.

\begin{figure}[!t] 
\centering \includegraphics[width=\columnwidth]{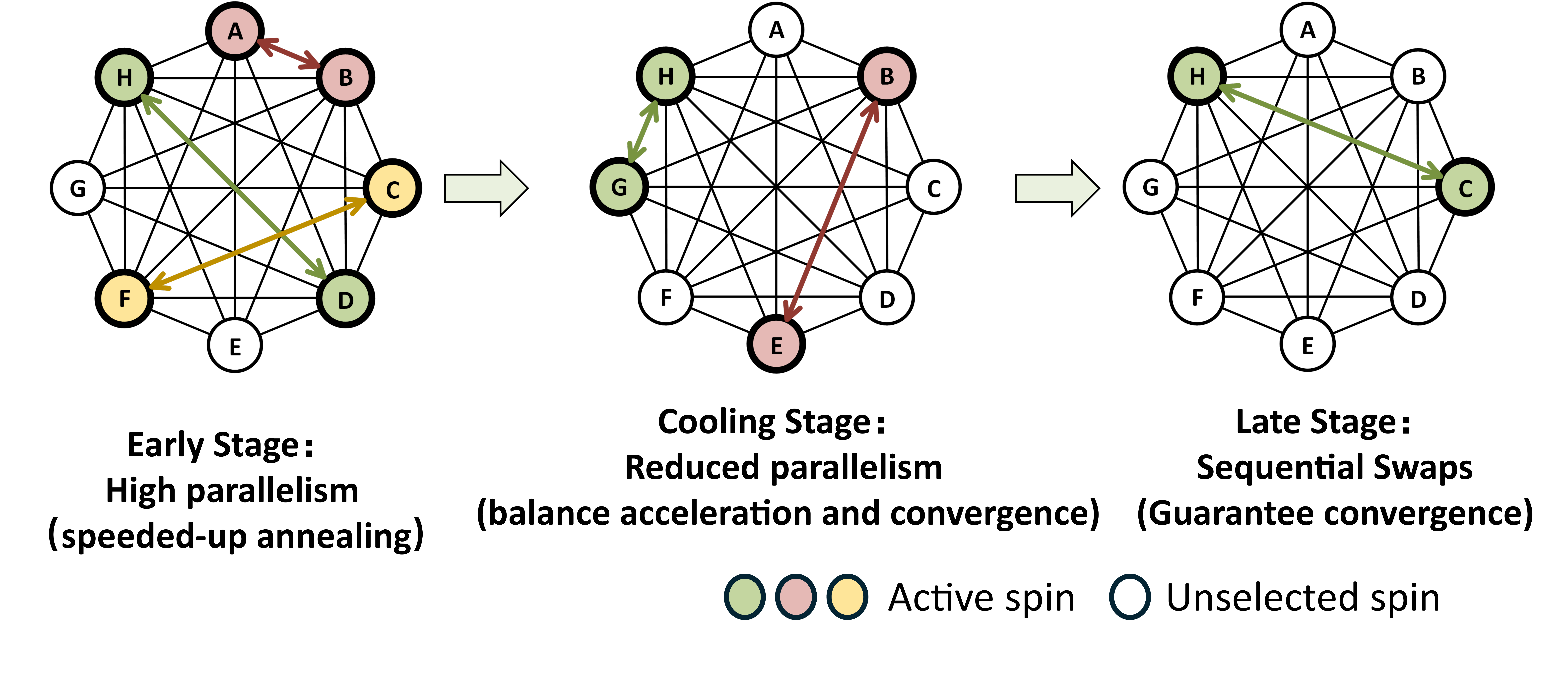} 
\captionsetup{justification=raggedright,singlelinecheck=false}
\caption{Example of CSPS operation for an 8-city TSP.}
\label{fig:csps_example} 
\end{figure}

\subsection{Cooling-Scheduled Parallel Swaps}

As discussed in Section II, the conventional SA process for TSP is inherently sequential. Every accepted city-pair swap intrinsically alters the global route cost, introducing strict data dependencies for subsequent swap evaluations. This serial bottleneck severely limits the update parallelism, resulting in prohibitive latency for CIM-based TSP solvers. To maximize hardware utilization without compromising annealing convergence, we propose a Cooling-Scheduled Parallel Swaps (CSPS) strategy.

The core concept of CSPS is to dynamically modulate the swap parallelism in accordance with the annealing progression. Rather than restricting the evaluation to a single candidate per step, the proposed method permits the concurrent processing of multiple city-pair swaps during the early, high-temperature stages, and subsequently tapers this parallelism as the system cools. Quantitatively, the number of concurrent swap candidates at annealing step $t$ is governed by:
\begin{equation}
K_t=\operatorname{round}\!\left(1+(K_{\max}-1)e^{-a t/T}\right)
\end{equation}
where $K_{\max}$ denotes the maximum allowable parallelism, $a$ is a configurable decay factor controlling the cooling rate of the parallel schedule, and $T$ represents the total number of annealing steps. In our evaluations, $K_{\max}$ is configured to $5$ as a trade-off between rapid exploration and hardware constraints. A smaller $K_{\max}$ may limit early-stage exploration, while a larger value brings limited benefit due to the block-level parallelism constraint of the CIM array. Governed by this exponential schedule, $K_t$ initializes near $K_{\max}$ and monotonically converges to $1$ towards the end of the annealing cycle. This mechanism inherently provides a smooth transition from aggressive parallel exploration to fine-grained, near-serial refinement.

Figure 6 illustrates an 8-city example of the CSPS execution. In the early (high temperature) stage, the schedule adopts high swap parallelism, allowing multiple independent city-pair candidates to be explored simultaneously to drastically accelerate the global search. As the system enters the intermediate cooling stage, the permitted parallelism is systematically reduced, restricting the number of concurrent swaps to maintain a delicate balance between search acceleration and thermodynamic stability. Finally, in the late (low-temperature) stage, the update pattern reverts to essentially sequential swaps. This late-stage serialization reinstates the rigorous dependency-aware behavior critical for reliable convergence to the global optimum.
Compared to prior parallel-update methodologies \cite{Lu_Clustered_Annealer, Chu_Annealing_Processor, Kong_Compute_in_Memory, yamamoto2020statica}, which frequently suffer from solution degradation due to approximation or incur substantial digital control overhead, the proposed CSPS strategy is seamlessly co-designed with the folded-mapping CIM architecture. Crucially, CSPS avoids the hardware penalty of complex parallel probability-evaluation circuits and preserves the integrity of the full search space without resorting to heuristic city clustering. By dynamically tailoring the concurrency of swap evaluations strictly to the thermal state of the annealing process, CSPS achieves an optimal balance between hardware throughput and optimization quality, enabling high-speed, large-scale TSP solving with robust convergence guarantees.

\section{Evaluation }
\subsection{Experimental Setup}
To comprehensively validate the proposed CIM-based Ising annealer, we developed a cross-layer evaluation framework that assesses both algorithmic efficacy and hardware performance. The hardware metrics including chip area, latency, and power consumption, are extracted using a customized simulator built upon NeuroSim~\cite{peng2020dnn+} and MICSim~\cite{wang2025micsim}. Crucially, to provide a realistic assessment of analog computing fidelity, bitline (BL) and sourceline (SL) wire-resistance models are integrated into the framework to capture parasitic IR-drop effects within large-scale CIM arrays.

\begin{table}[!t]
\centering
\caption{Circuit Simulation Settings}
\label{tab:circuit_setting_result}
\resizebox{\columnwidth}{!}{%
\begin{tabular}{|l|r|r|r|r|}
\hline
\textbf{} & \textbf{Bays29} & \textbf{Berlin52} & \textbf{KroA100} & \textbf{KroA150} \\
\hline
Array size (cells) & $174^2\!\times\!2$  & $416^2\!\times\!2$ & $1000^2\!\times\!2$ & $1950^2\!\times\!2$ \\
\hline
Block size (cells) & $29^2\!\times\!2$ & $52^2\!\times\!2$ & $100^2\!\times\!2$ & $150^2\!\times\!2$ \\
\hline
Max swaps/cycle & 1.25 & 1.75 & 2.5 & 3 \\
\hline
Avg swaps/cycle$^{*}$ & 1.12 & 1.37 & 1.73 & 1.98 \\
\hline
Array utilization (\%) & 80.56 & 81.25 & 100 & 88.76 \\
\hline
\multicolumn{5}{l}{$^{*}$ Avg swaps/cycle = Total swaps / total cycles} \\
\end{tabular}
}
\end{table}

At the algorithmic level, solving accuracy is quantified by the ratio of the known optimal distance to the obtained route distance, with all inter-city distances quantized to 6-bit precision. To demonstrate the scalability of the proposed architecture, we construct fully connected Ising models for four standard TSPLIB \cite{reinelt1991tsplib} benchmarks of varying problem sizes: Bays29, Berlin52, KroA100, and KroA150. Furthermore, at the circuit level, the functional correctness of the proposed 2T1R CIM macro is simulated and verified using a calibrated 40nm 3-level cell RRAM device model~\cite{Sun_RRAM_Crypto}.

Table~\ref{tab:circuit_setting_result} summarizes the detailed circuit-level simulation parameters for the evaluated TSP benchmarks. To accommodate varying problem scales, the folded-mapping configurations including the physical array footprint, logical block dimensions, and hardware parallelism, are explicitly tailored for each instance. Naturally, as the TSP size scales, both the required CIM array dimensions and the maximum allowable swap parallelism increase. Notably, despite this scaling, the proposed folded mapping scheme consistently sustains high array utilization across all benchmarks, effectively overcoming the sparsity penalties of conventional designs. Furthermore, the average number of swaps executed per cycle is dynamically regulated by the proposed CSPS strategy, which directly reflects the effective hardware parallelism maintained throughout the annealing trajectory.

\begin{figure}[!t] 
\centering \includegraphics[width=0.9\columnwidth]{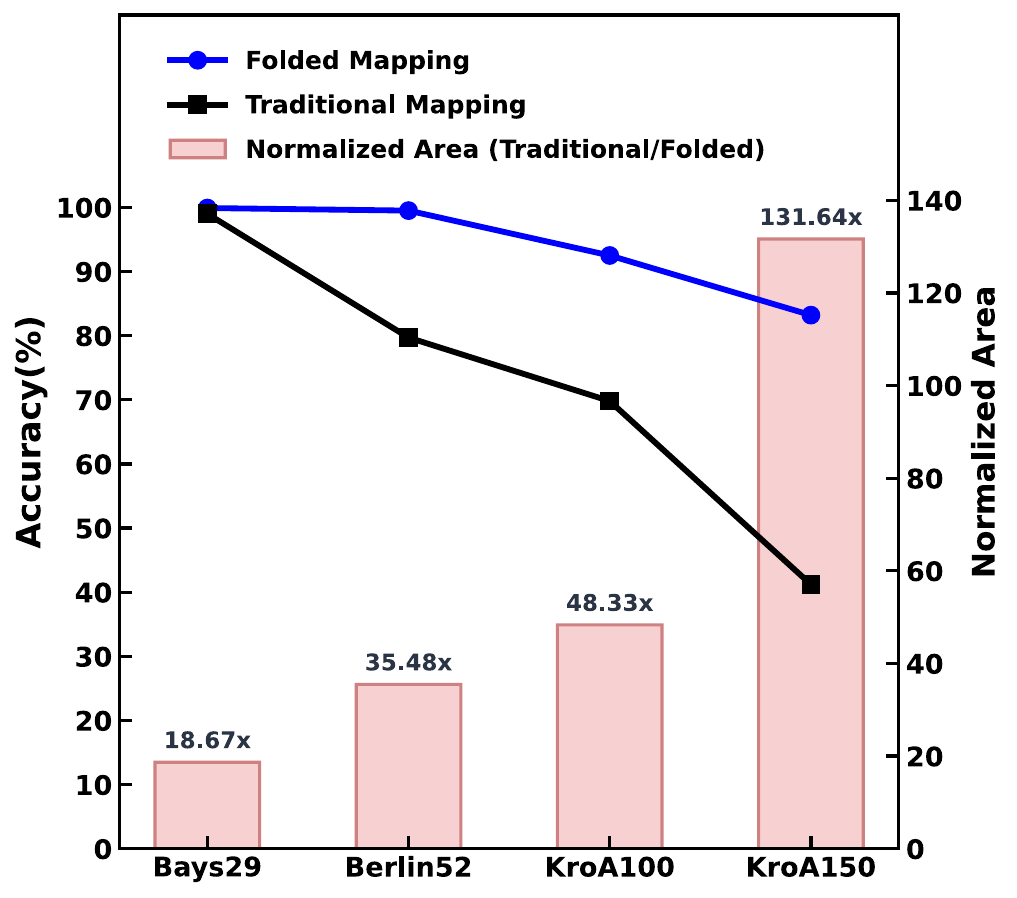} 
\captionsetup{justification=raggedright,singlelinecheck=false}
\caption{Comparison of accuracy and area between CIM Ising annealer with traditional mapping and folded mapping for Bays29, Berlin52, KroA100 and KroA150.} \label{fig7} 
\end{figure}

\begin{figure}[!t]
\centering
\vspace{0.3\baselineskip} 
\includegraphics[width=\columnwidth]{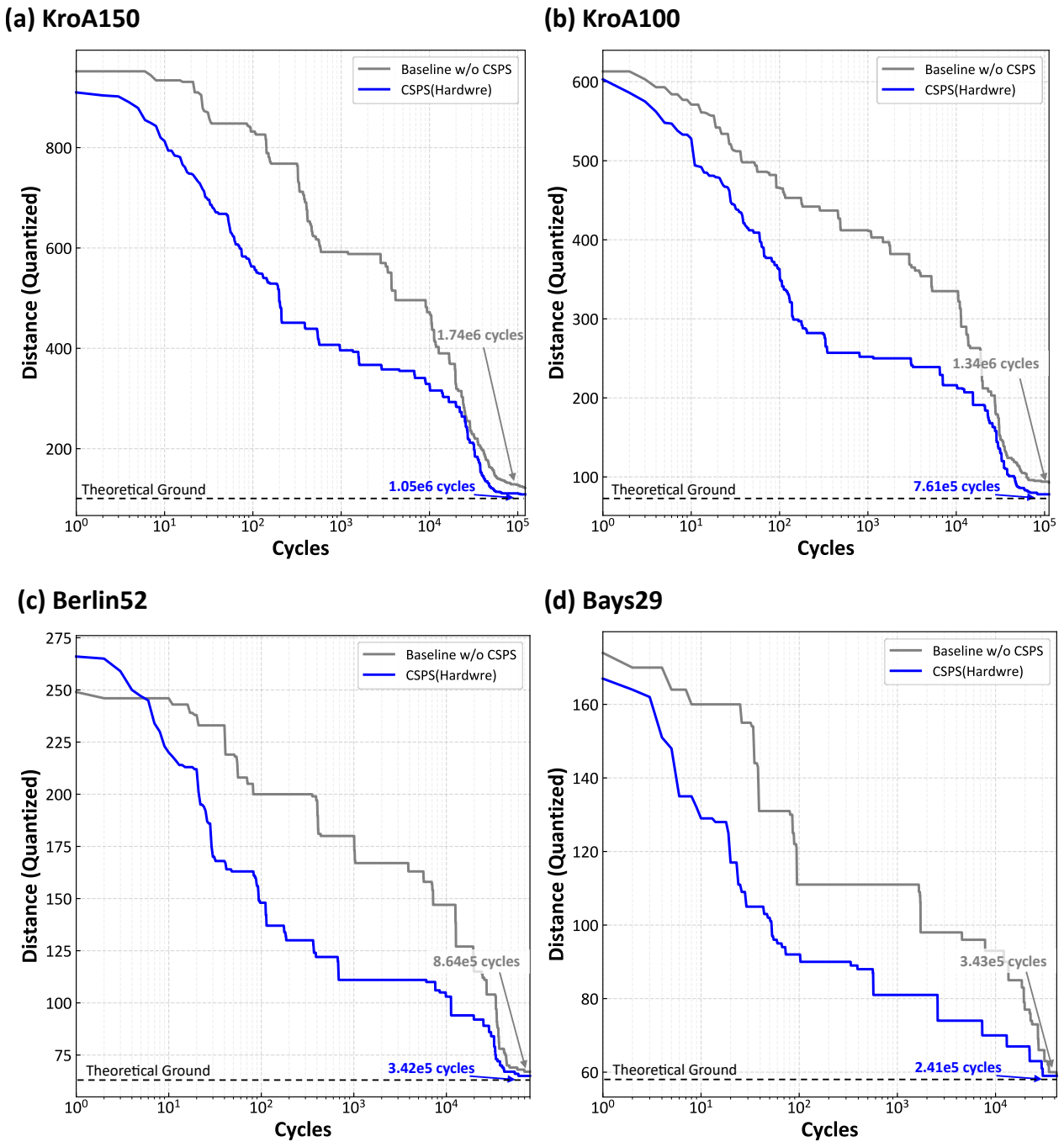}
\captionsetup{justification=raggedright,singlelinecheck=false}
\caption{Comparison of annealing process between baseline (without CSPS) and CSPS for (a) KroA150; (b) KroA100; (c) Berlin52; (d) Bays29.}
\label{fig8}
\end{figure}

\begin{table*}[t]
\centering
\caption{Comparison Table with State-of-the-Art Works}
\label{tab:comparison}

\resizebox{0.8\textwidth}{!}{%
\begin{tabular}{|l|c|c|c|c|c|c|}
\hline
\textbf{} & \textbf{ISSCC'20~\cite{yamamoto2020statica}} & \textbf{IEDM'22~\cite{Lu_Clustered_Annealer}} & \textbf{ISSCC'24~\cite{Chu_Annealing_Processor}} & \textbf{ESL'23~\cite{Tao_Annealing_Ising}} & \textbf{ISCAS'25~\cite{Kong_Compute_in_Memory}} & \textbf{This work} \\
\hline
Technology & 65nm & 14nm & 40nm & 28nm & 16/14nm & 40nm \\
\hline
Device Type & SRAM & FinFET & SRAM & CMOS & FinFET & RRAM \\
\hline
Target COP & Max-Cut & TSP & TSP & TSP & TSP & TSP \\
\hline
\# of Spins & 512 & 150 (Clustered) & 101 (Clustered) & 22 & 96 (Clustered) & 29 $\sim$ 150 \\
\hline
Weight Precision (bits) & 5 & 8 & 6 & 16 & 8 & 6 \\
\hline
Annealing Strategy & SCA & SA & SA & SA & SA & CSPS \\
\hline
Accuracy (\%) & 99\% & 85\% & 95\% & 71.4\% & 88.7\% & 85.0\% $\sim$ 99.9\% \\
\hline
Time to Solution (ms) & 0.009 & 2.78 & 2.31 & N/A & 0.0124 & 0.48 $\sim$ 2.10 \\
\hline
$^{\mathrm{*}}$Norm. Power (mW) & 245.78 & 1.35 & 110.00 & 83.88 & 6.56 & 0.14 $\sim$ 4.3 \\
\hline
$^{\mathrm{\dagger}}$Norm. Area (mm$^2$) & 4.54 & 4.90 & 2.41 & 12.86 & 0.20 & 0.016 $\sim$ 1.56 \\
\hline
\multicolumn{7}{p{0.9\linewidth}}{$^{*}$ Norm. Power = Power $\times$ (40 / feature size\,nm)$^2$;\ $^{\dagger}$ Norm. Area = Area $\times$ (40 / feature size\,nm)$^2$} \\
\end{tabular}
}
\end{table*} 

\subsection{Experiment Results}
Figure 7 compares the proposed folded mapping with traditional diagonal mapping across Bays29, Berlin52, KroA100, and KroA150. The traditional mapping achieves only $0.99\times$, $0.77\times$, $0.76\times$, and $0.60\times$ the accuracy of folded mapping, respectively, while requiring $18.67\times$, $35.48\times$, $48.33\times$, and $131.64\times$ larger array footprint. By compacting valid distance coefficients and shortening the effective BL length, folded mapping maintains over $90\%$ accuracy on Bays29, Berlin52, and KroA100, and $85.0\%$ on KroA150, demonstrating better scalability in both solution quality and hardware cost.

Figure 8 demonstrates the transient annealing behavior of the proposed design versus conventional SA. By accommodating multiple concurrent swap evaluations within the same temperature stage, CSPS rapidly traverses the solution space while fully preserving the algorithmic convergence trajectory. It also improves block-level concurrency, activating up to 10 blocks for KroA100 and 12 blocks for KroA150 in a single cycle. As a result, the proposed method consistently discovers shorter route distances with lower latency than serial SA. This latency reduction becomes increasingly pronounced in larger-scale problems, achieving up to a $40\%$ speedup on KroA150. These convergence profiles indicate that CSPS not only minimizes the overall annealing latency but also enhances search efficiency, driving the Ising annealer toward superior, lower-cost solutions with fewer total update rounds.

Table 2 summarizes the comparison with recent state-of-the-art Ising-annealer-based solvers. Unlike several prior TSP designs that rely on clustered formulations and reduce the effective problem size, the proposed design directly supports TSP instances ranging from 29 to 150 cities. For Bays29, the proposed design achieves $99.9\%$ accuracy with only $0.016~\mathrm{mm}^2$ normalized area, $0.14~\mathrm{mW}$ normalized power, and $0.48~\mathrm{ms}$ time-to-solution. For KroA150, it maintains $85.0\%$ accuracy with $1.56~\mathrm{mm}^2$ normalized area, $4.3~\mathrm{mW}$ normalized power, and $2.10~\mathrm{ms}$ time-to-solution. Compared with the in-memory clustered annealer~\cite{Lu_Clustered_Annealer}, the proposed design achieves a 68\% reduction in normalized area and a 25\% reduction in time-to-solution, while also showing clear advantages over other state-of-the-art designs in hardware cost, power efficiency, and solving latency with competitive solution quality. These results demonstrate that the combination of folded mapping and CSPS provides an efficient and scalable CIM-based Ising annealer solution for large-scale TSPs.

\section{Conclusion}

This paper presents an area-efficient 2T1R CIM-based Ising annealer for large-scale TSP optimization, leveraging the synergy of a Folded Mapping scheme and a Cooling-Scheduled Parallel Swaps strategy. To address the critical challenges of low hardware utilization, excessive area overhead, and IR-drop-induced fidelity loss in conventional analog CIM architectures, the proposed design compacts order-associated distance blocks into a significantly smaller physical footprint. By employing 2T1R block-level masking, the architecture ensures conflict-free partial-distance evaluation during high-speed annealing. Furthermore, the CSPS strategy effectively breaks the sequential update bottleneck, dynamically optimizing annealing parallelism to accelerate convergence. Extensive evaluations on TSP benchmarks ranging from 29 to 150 cities demonstrate that our design provides substantial improvements in area efficiency, solving latency, and hardware scalability. These results highlight the potential of the proposed architecture as a robust and efficient CIM-based hardware paradigm for solving complex combinatorial optimization problems.

%\section{Acknowledgments}
\begin{acks}
This work was supported in part by the Guangdong Province
Project under Grant No. 2025D03J0004, in part by the Guangdong-Macao Joint Laboratory Project under Grant No. 2025B1212150003, in part by the Guangzhou Talent Plan under Grant No. 2025Y01Q003.
\end{acks}

%\section{Appendices}

\bibliographystyle{ACM-Reference-Format}
\bibliography{Reference}

%\appendix



\end{document}